\documentclass[pra,aps,twocolumn,nofootinbib,superscriptaddress,showkeys]{revtex4}

\usepackage{amsmath}
\usepackage{amssymb}
\usepackage[dvips]{graphicx}
\usepackage{dcolumn}
\usepackage{bm}
\usepackage[driverfallback=dvips]{hyperref} 
\usepackage{setspace}
\usepackage{amsfonts}
\usepackage{rotating}
\usepackage{makeidx}
\usepackage{amsthm}
\usepackage{bbold}
\usepackage{float}
\usepackage{subfigure}
\usepackage[english]{babel}

\begin{document}

 \title{A scheme for measurement-based mixed-boundary punctures on the toric
code}

\author{Yao Shen}
\email[Corresponding author: ]{shenyaophysics@hotmail.com;\\shenyao@ppsuc.edu.cn}
\affiliation{School of Criminal Investigation, People's Public Security University
of China, Beijing 100038, China}

\date{\today}
\begin{abstract}
In this work, we propose a measurement-based scheme for mixed-boundary
punctures on the toric code that exhibits non-Abelian anyonic statistics.
The advantage of this scheme lies in its ability to achieve communication
protocols through a series of measurement operations on fixed-position
mixed-boundary punctures, without the need to move them. This study
presents a teleportation protocol based on measurement-based mixed-boundary
punctures, a braiding protocol, and a preliminary quantum masking
scheme. This measurement-based scheme not only preserves the robustness
of topological protection but also lowers the barrier to physical
implementation, thereby providing a more feasible pathway toward building
a practical quantum processor on the defect model of the toric code.
The results provide a novel approach for topological quantum computing
and the simulation of communication protocols in quantum information.
\end{abstract}

	
 \maketitle

\section{Introduction}

Two-dimensional fractional statistics were first discovered by Leinaas
and Myrheim in 1977\cite{key-1}. The following year, 't Hooft also
observed this exotic statistical phenomenon within the framework of
gauge theory\cite{key-12}. Four years later, Frank Wilczek systematically
discussed two-dimensional fractional statistics in detail and gave
an initial outlook on possible physical realizations\cite{key-10}.
Two years after that, Bertrand Halperin, for the first time, observed
the quasiparticle---anyon---in experiments on the fractional quantum
Hall effect\cite{key-8}, thereby bringing anyons into the view of
researchers.

Since then, research on fractional statistics and the excitation of
their quasiparticles has sparked a wave of interest. Among the many
research models, the toric code (or surface code) proposed by Kitaev
stands out prominently due to its exact solvability and relative ease
of realization in practice\cite{key-6,key-4,key-13,key-14}. However,
the low-energy excitations in the early models --- Abelian anyons
--- are not suitable for topological quantum computation because
they correspond to one-dimensional representations of the braid group,
which are trivial. The realization of properties such as fault tolerance
requires topological features, and the most crucial manifestation
of topological properties demands at least two-dimensional representations
of the braid group\cite{key-4,key-13,key-14,key-52,key-50,key-47}.
Therefore, topological quantum computation requires non-Abelian anyons,
but realizing non-Abelian anyons is not so easy. Through the unremitting
efforts of researchers, it has been found that creating defects in
Kitaev's exactly solvable toric code can achieve the statistical properties
of non-Abelian anyons\cite{key-45,key-43,key-42,key-41,key-39,key-37,key-35,key-33,key-31,key-29,key-27}.

All defects on the toric code can be classified into two types: point-like
local punctures\cite{key-42,key-41,key-39,key-37,key-35} and nonlocal
string-like twists\cite{key-33,key-31,key-29,key-27}. Each type has
its own characteristics, and both can exhibit the non-Abelian fractional
statistics of Majorana zero modes\cite{key-33,key-31,key-29,key-27,key-23,key-21,key-19}.
Later, A. Benhemou et al. combined these two types of defects into
a mixed-boundary punctures model that can exhibit Ising anyon statistics,
thereby making topological quantum computation on the toric code feasible\cite{key-43}.
They provided a discussion on the construction of symmetric space
states and operations. Subsequently, we further supplemented their
work by discussing antisymmetric space states and operations. In addition,
we presented detailed discussions on the noise resistance properties
of the mixed-boundary punctures model, the universal Clifford gate
set, 3\nobreakdash-qubit and 5\nobreakdash-qubit stabilizer codes,
a preliminary three-partite information masking scheme, and the representation
of the braid group in the mixed-boundary punctures model\cite{key-17,key-49}.

In this paper, we first review in Section\,2 the toric code model,
Ising anyons, and the mixed-boundary punctures method proposed by
A. Benhemou et al. for realizing non-Abelian statistics on the toric
code. In Section\,3, we present a teleportation protocol based on
measurement-based mixed-boundary punctures. On this basis, in Sections\,4
and\,5 we discuss, respectively, a braiding protocol for mixed-boundary
punctures and a preliminary quantum masking scheme under this measurement\nobreakdash-based
approach. The advantage of our work lies in the fact that it is not
necessary to move the mixed-boundary punctures on the toric code;
instead, the non-Abelian statistical behavior of Ising anyons and
the simulation of some typical schemes in quantum communication are
achieved solely through unitary measurements on the mixed-boundary
punctures.

\section{Ising anyon and the mixed-boundary punctures model on the toric code}

\subsection{The Abelian anyon and Ising anyon}

The toric code is a spin lattice model defined on a boundaryless or
closed surface (like a torus), renowned for its exact solvability.
Its low-energy excitations of the gapped Hamiltonian are the well-known
Abelian anyons. The inequivalent irreducible representations of the
braiding group for Abelian anyons are one-dimensional (merely phase
factors), which are insufficient for topological quantum computation.
The quantum double model for any finite group, proposed by Kitaev,
can produce non-Abelian anyons and thus resolves this difficulty.
Among these, the simplest non-Abelian anyons are the Ising anyons
utilized in this work.

\selectlanguage{english}%
\begin{figure}
\begin{center}
\includegraphics[clip,scale=0.4]{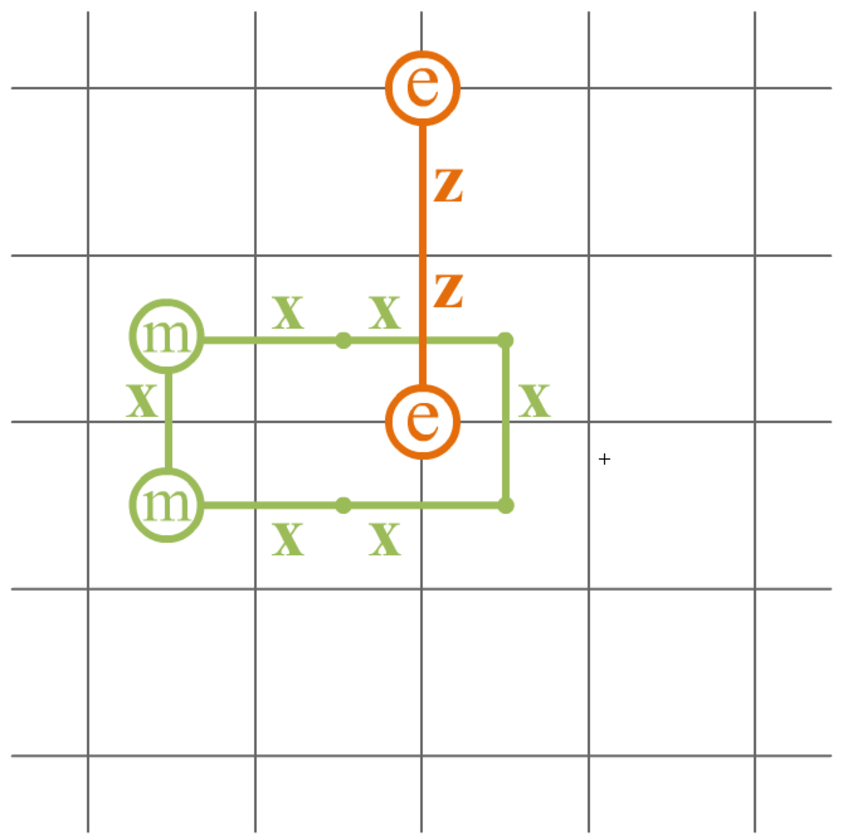}\caption{The square lattice grid model. The excitation $e$ is created on the
vertex and $m$ on the plaquette. Both $e$ and $m$ are modular $2$.
Moving $e$ and $m$ uses Pauli $Z$ and $X$ operations in sequence.}
\end{center}
\end{figure}

The reduced toric code model transforms from a hexagonal honeycomb
lattice model to a square lattice grid model, as shown in Fig.1.
The Hamiltonian is thus simplified to a four-body interaction,
\begin{equation}
H=-J\sum_{v}A_{v}-J^{'}\sum_{p}B_{p},
\end{equation}
 where $A_{v}$ and $B_{p}$ are the stabilizers on the vertices and
plaquettes of the lattice respectively and $A_{v}=\prod_{v}\sigma_{j}^{x}$,
$B_{p}=\prod_{p}\sigma_{j}^{z}$. $\sigma$ are Pauli operators. The
eigenvalues of $A_{v}$ and $B_{p}$ are $1$. When both are
+1, the system is in its ground state. The ground state degeneracy
is $4$; therefore, the toric code features a total of four quasiparticle
types, namely four superselection sectors $I$ (the vacuum), $e$
(the electronic charge on the vertex), $m$ (the magnetic charge
on the plaquette) and the fermion $\varepsilon=e\times m$. The Abelian
anyons are modular $2$ which means $e\times e=m\times m=\varepsilon\times\varepsilon=1$
and the fusion rules are
\begin{equation}
e\times m=\varepsilon,\,e\times\varepsilon=m,\,m\times\varepsilon=e.
\end{equation}

\selectlanguage{english}%
\begin{figure}
\begin{center}
\includegraphics[viewport=0bp 60bp 480bp 400bp,clip,scale=0.4]{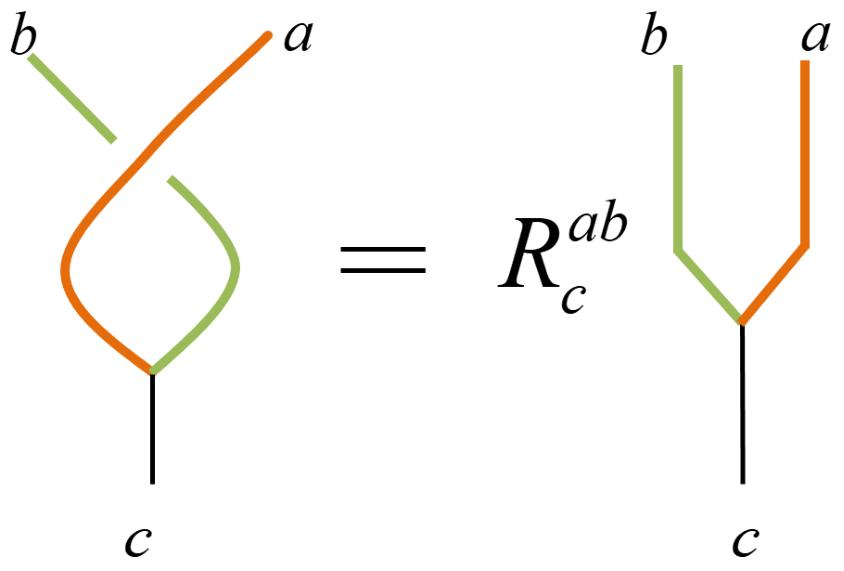}\caption{The braiding operation is defined as an exchange where the left strand
crosses over the right strand.}
\end{center}
\end{figure}

The R-symbol of the braiding operation is shown in Fig.2. The subscript
of $R$ denotes the fusion charge. It is worth noting that the R-symbol
of Abelian anyons is related to the braiding order of the two constituent
particles, thus giving:
\begin{equation}
\begin{array}{c}
R_{\varepsilon}^{em}=-R_{\varepsilon}^{me}=1,R_{e}^{\varepsilon m}=-R_{e}^{m\varepsilon}=1,\\
R_{m}^{e\varepsilon}=-R_{m}^{e\varepsilon}=1,R_{1}^{ee}=R_{1}^{mm}=-R_{1}^{\varepsilon\varepsilon}=1.
\end{array}
\end{equation}

The simplest non-Abelian anyon, the Ising anyon with Chern number
1, has three quasiparticle types: \foreignlanguage{english}{the vacuum
$1$, the Majorana fermion $\psi$ and the vortex $\sigma$}. It is
noteworthy that the fusion of \foreignlanguage{english}{the vortex
$\sigma$} yields two possible outcomes: either the vacuum or a \foreignlanguage{english}{the
Majorana fermion $\psi$}.
\begin{equation}
\psi\times\psi=1,\,\psi\times\sigma=\sigma,\,\sigma\times\sigma=1+\psi.\label{eq000-1}
\end{equation}

Likewise, the R-symbol gives the braiding rules as follows:
\begin{equation}
\begin{array}{c}
R_{1}^{\psi\psi}=-1,\:R_{1}^{\sigma\sigma}=\varkappa {\rm e}^{-\frac{{\rm i}\pi c}{8}}={\rm e}^{-\frac{{\rm i}\pi}{8}},\\
R_{\sigma}^{\psi\sigma}=R_{\sigma}^{\sigma\psi}=-{\rm i}^{c}=-{\rm i},\:R_{\psi}^{\sigma\sigma}=\varkappa {\rm e}^{\frac{{\rm i}3\pi c}{8}}={\rm e}^{\frac{{\rm i}3\pi}{8}}.
\end{array}\label{eq001}
\end{equation}
\foreignlanguage{english}{where the topological spin and the Frobenius-Schur
indicators of vortices read
\begin{equation}
\begin{array}{c}
\theta_{\sigma}={\rm exp}({\rm i}\pi c/8),\,\theta_{1}=1,\:\theta_{\psi}=-1,\\
\varkappa_{\sigma}=(-1)^{(c^{2}-1)/8},\:\varkappa_{1}=\varkappa_{\psi}=1.
\end{array}
\end{equation}
}

\subsection{The mixed-boundary punctures model on the toric code}

For topological quantum computation, only non-Abelian anyons are meaningful,
as it requires two- or higher-dimensional inequivalent irreducible
representations of the braid group. The Abelian anyons on the toric
code correspond to one-dimensional diagonal representations (i.e.,
a global phase) and thus cannot realize a protected non-local space.
Consequently, researchers have explored how to realize the statistical
properties of non-Abelian anyons on the exactly solvable toric code.
This research mainly follows two directions. One is punctures---creating
holes on the toric code with boundary stabilizers stabilized by non-contractible
loops\cite{key-42,key-41,key-39,key-37,key-35}. The other is twists---endpoints
of non-local linear domain walls formed by twisting the lattice operations\cite{key-33,key-31,key-29,key-27}.
Both of these approaches, known as defects on the toric code, can
exhibit the statistical properties of non-Abelian Ising anyons, each
with its own advantages\cite{key-33,key-31,key-29,key-27,key-23,key-21,key-19}.

\selectlanguage{english}%
\begin{figure}
\begin{center}
\includegraphics[clip,scale=0.45]{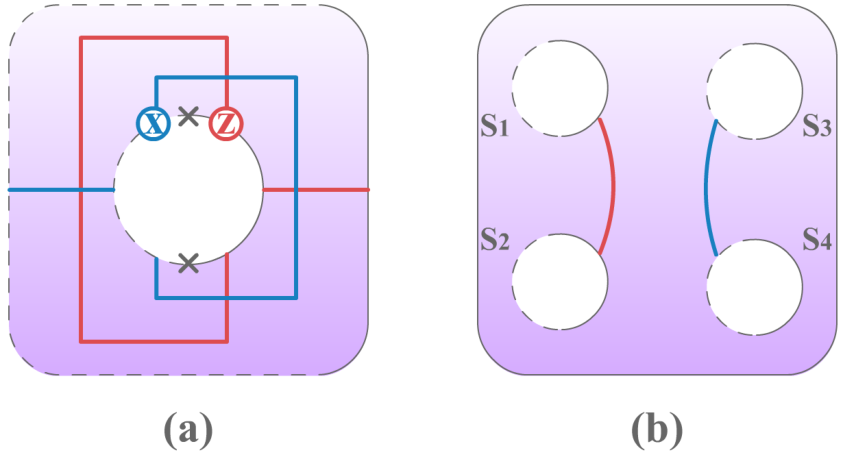}\caption{The definition of the mixed-boundary punctures on the toric code.
The smooth boundary, represented by dashed lines, is stabilized by
Pauli X, while the rough boundary, represented by solid lines, is
stabilized by Pauli Z. Their intersections correspond to two twists.
The particles e and m are excited in pairs within the mixed-boundary
punctures. The minimal unit exhibiting Ising anyon statistics consists
of four mixed-boundary punctures.}
\end{center}
\end{figure}

Later, in 2022, A. Benhemou et al. combined the advantages of these
two types of defects on the toric code and proposed a mixed-boundary
punctures model (see Fig.3)\cite{key-43}. The mixed-boundary punctures
model is a puncture model with half smooth boundary (dashed lines)
and half rough boundary (solid lines), where the junctions between
the two boundaries are two twists denoted by crosses. The smooth boundary
is stabilized by Pauli $X$, and the rough boundary is stabilized
by Pauli $Z$ (see Fig.3(a)). The particles excited in the mixed-boundary
punctures model on the toric code also appear in pairs, and the excitations
reside inside the mixed-boundary punctures, so the system remains
in the ground state. The string connecting mixed-boundary punctures
for an electric charge $e$ is $Z$, while the string for a magnetic
charge $m$ is $X$. To exhibit the non-Abelian Ising anyon statistics,
at least four mixed-boundary punctures are required (see Fig.3(b)).

\selectlanguage{english}%
\begin{figure}
\begin{center}
\includegraphics[clip,scale=0.5]{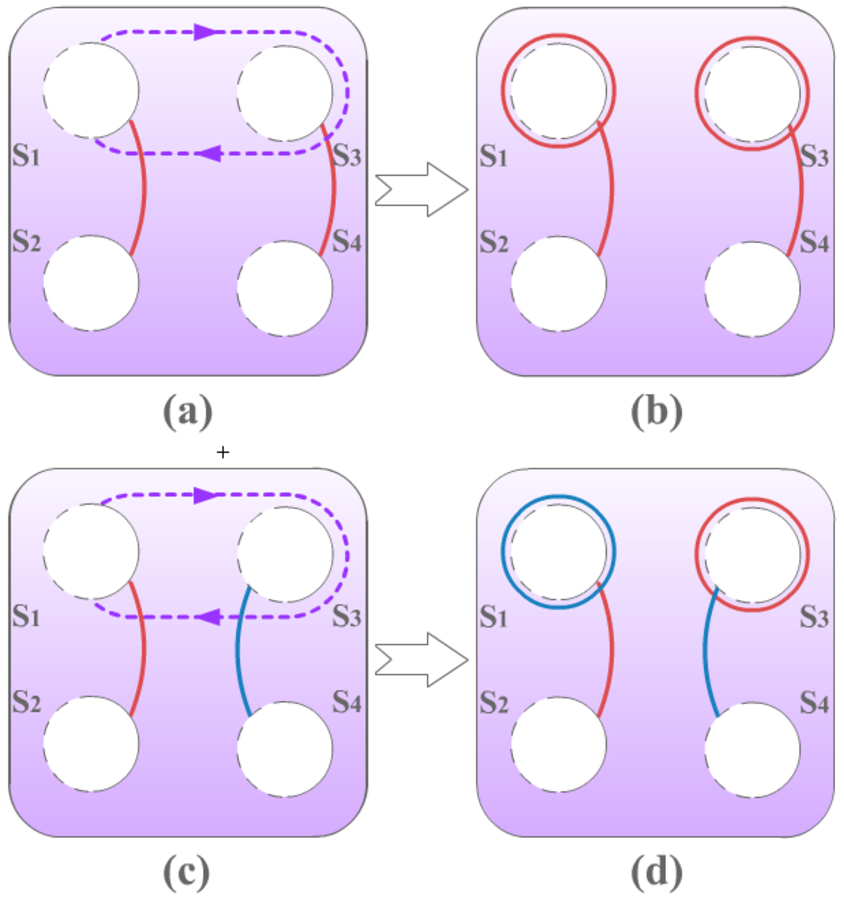}\caption{Two different types of braiding of excitations. In (a), the same type
of $e$ particles are excited within the four mixed-boundary punctures;
braiding $s_{3}$ around $s_{1}$ once does not change the overall
system, as shown in (b), where $s_{3}$ and $s_{1}$ are stabilized
by the same type of Pauli $Z$ operator. In (c), $e$ particles are
excited in two of the mixed-boundary punctures and $m$ particles
in the other two; braiding $s_{3}$ around $s_{1}$ once then introduces
an overall phase factor of $-1$ to the system, because $s_{3}$ and
$s_{1}$ are now stabilized by different types of Pauli operators
(d).}
\end{center}
\end{figure}

In the symmetric subspace, the superposition state of a pair of electric charges and a pair of magnetic charges is encoded by Benhemou as the ground states of the symmetric subspace $\left\{ \left|(s_{1}s_{2},+)(s_{3}s_{4},+)\right\rangle ,\,\left|(s_{1}s_{2},-)(s_{3}s_{4},-)\right\rangle \right\} $\cite{key-43}.
\begin{equation}
\left|s_{1}s_{2},\pm\right\rangle =\frac{\left|e_{1}e_{2}\right\rangle \pm\left|m_{1}m_{2}\right\rangle }{\sqrt{2}}.
\end{equation}
These ground states satisfy the following braiding evolution matrix
$B$ and the fusion matrix $F$ for Ising anyon statistics.
\begin{equation}
B=FR^{2}F^{-1}={\rm e}^{-{\rm i}\frac{\pi}{4}}\left(\begin{array}{cc}
0 & 1\\
1 & 0
\end{array}\right),\:F=\frac{1}{\sqrt{2}}\left(\begin{array}{cc}
1 & 1\\
1 & -1
\end{array}\right).
\end{equation}
Braiding two punctures that host the same type of particle leaves
the state invariant. For instance, as shown in Figs.4(a)--4(b),
moving an $e$ particle from $s_{1}$ once around an $e$ particle
in $s_{3}$ does not change the system's state (and similarly if both
contain $m$ particles). Conversely, braiding punctures with different
particle types introduces a phase factor of $1$. Figs.4(c)--4(d)
demonstrate that when $s_{1}$'s $e$ particle encircles an $m$ particle
in $s_{3}$, the state acquires a negative sign; the same outcome
occurs if $s_{1}$ holds an $m$ and $s_{3}$ an $e$. In this context,
a single braiding loop between $s_{1}$ and $s_{3}$ realizes the
Pauli $X$ operation, whereas Pauli $Z$ corresponds to moving two
$\psi$ particles to $s_{1}$ and $s_{2}$.

Based on the work of A. Benhemou et al., we have constructed the antisymmetric
subspace, as well as single-qubit quantum gates and the universal
Clifford gate set. In both the symmetric and antisymmetric subspaces,
we have discussed the 3- and 5-qubit stabilizer codes and the correspondence
between the mixed-boundary puncture model representation of the braid
group and the qubit representation. These subsequent efforts of ours
provide a feasible approach for the implementation of quantum circuits
and fault-tolerant quantum computation\cite{key-17,key-49}.

\section{The teleportation scheme for the measurement-based mixed-boundary
punctures}

Quantum teleportation is of great significance to quantum information
science. Within the framework of the no-cloning theorem, it provides
an effective means for transmitting quantum states. By enabling the
transfer of quantum states without physically transporting the actual
carrier, quantum teleportation makes long-distance quantum communication
and distributed quantum computing possible.

In 2008, P. Bonderson et al. proposed a scheme for realizing topological
quantum gates without braiding anyons\cite{m}. Subsequently, in 2015,
H. X. Zheng et al. discussed a measurement-based approach to braiding
in the Schr\"{o}dinger picture\cite{key-21}. Here, within the framework
of the mixed-boundary punctures model, we discuss its measurement-based
method to realize the topological statistical properties of Ising
anyons without physically moving the punctures.

As shown in Fig.5, to demonstrate the teleportation scheme for measurement-based
mixed-boundary punctures, we need three Ising anyons $\sigma_{1},\sigma_{2},\sigma_{3}$,
i.e., six mixed-boundary punctures $s_{1},s_{2},s_{3},s_{4},s_{5},s_{6}$.
The first two Ising anyons serve as ancillas. The goal is to transfer
the quantum state of $\sigma_{3}$ to $\sigma_{1}$ in a measurement-based
manner without physically moving the punctures, thereby realizing
the teleportation scheme.

\selectlanguage{english}%
\begin{figure}
\begin{center}
\includegraphics[clip,scale=0.6]{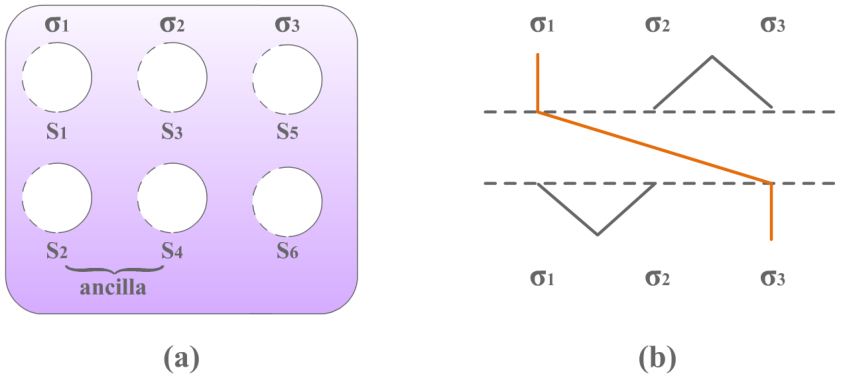}\caption{The teleportation scheme for the measurement-based mixed-boundary
punctures. (a) model with three Ising anyons (six mixed-boundary punctures)
(b) a schematic diagram for the teleportation scheme. }
\end{center}
\end{figure}

\begin{itemize}
\item The symmetric subspace
\end{itemize}
In the symmetric space, the state of the ancilla qubit is in the subspace
$\left\{ \left|\pm_{12}\pm_{34}\right\rangle \right\} $, and
\begin{equation}
\left|\pm_{12}\pm_{34}\right\rangle =\frac{1}{\sqrt{2}}\left(\left|1_{13},1_{24}\right\rangle \pm\left|\psi_{13},\psi_{24}\right\rangle \right),\label{a}
\end{equation}
where
\begin{equation}
\begin{array}{ccc}
\left|1_{13}1_{24}\right\rangle  & = & \frac{1}{\sqrt{2}}\left(e_{1}e_{2}e_{3}e_{4}+m_{1}m_{2}m_{3}m_{4}\right),\\
\left|\psi_{13},\psi_{24}\right\rangle  & = & \frac{1}{\sqrt{2}}\left(e_{1}e_{2}m_{3}m_{4}+m_{1}m_{2}e_{3}e_{4}\right).
\end{array}\label{b}
\end{equation}
We assume the state to be teleported of $\sigma_{3}$ is $\alpha\left|+\right\rangle +\beta\left|-\right\rangle $.
The initial state of the ancilla qubit is $\left|1_{13},1_{24}\right\rangle $,
and $\sigma_{1},\sigma_{2}$ are assumed to be created by vacuum splitting.
The initial state of the 6-puncture system is
\begin{equation}
\begin{array}{ccc}
\left|\Psi_{i}\right\rangle  & = & \left|1_{13},1_{24}\right\rangle \left(\alpha\left|+\right\rangle +\beta\left|-\right\rangle \right)\\
 & = & \frac{1}{\sqrt{2}}\left(e_{1}e_{2}e_{3}e_{4}+m_{1}m_{2}m_{3}m_{4}\right)\left(\alpha\left|+\right\rangle +\beta\left|-\right\rangle \right)\\
 & = & e_{3}e_{4}e_{5}e_{6}\cdot e_{1}e_{2}\left(\frac{\alpha}{2}+\frac{\beta}{2}\right)\\
 &  & +m_{3}m_{4}m_{5}m_{6}\cdot m_{1}m_{2}\left(\frac{\alpha}{2}-\frac{\beta}{2}\right)\\
 &  & +m_{3}m_{4}e_{5}e_{6}\cdot m_{1}m_{2}\left(\frac{\alpha}{2}+\frac{\beta}{2}\right)\\
 &  & +e_{3}e_{4}m_{5}m_{6}\cdot e_{1}e_{2}\left(\frac{\alpha}{2}-\frac{\beta}{2}\right).
\end{array}
\end{equation}

The next step is to measure the particles in punctures $3$ and $5$.
If the particles are the same (both $e$ or both $m$), then the particles
in punctures 3 and 5 annihilate, and simultaneously the particles
in 4 and 6 annihilate. The final state of the system becomes
\begin{equation}
\begin{array}{ccc}
\left|\Psi_{f}\right\rangle  & = & \frac{\alpha}{2}\left(e_{1}e_{2}+m_{1}m_{2}\right)+\frac{\beta}{2}\left(e_{1}e_{2}+m_{1}m_{2}\right)\\
 & = & \frac{1}{\sqrt{2}}\left(\alpha\left|+\right\rangle _{12}+\beta\left|-\right\rangle _{12}\right).
\end{array}
\end{equation}
If the particles in punctures $3$ and $5$ are different, then first
create a $\psi$ in each of punctures $1,2,3,$ and $4$---i.e.,
perform a particle conversion---and then annihilate the particles
in punctures $3$ and $5$ together with the particles in $4$ and
$6$. At this time, the final state of the system also becomes
\begin{equation}
\Psi_{f}=\frac{1}{\sqrt{2}}\left(\alpha\left|+\right\rangle _{12}+\beta\left|-\right\rangle _{12}\right).
\end{equation}

Thus the teleportation scheme is finished in the symmetric subspace.
The state is teleported from $\sigma_{3}$ to $\sigma_{1}$.
\begin{itemize}
\item The antisymmetric subspace
\end{itemize}
Similar to the symmetric subspace, in the antisymmetric subspace $\left\{ \left|\pm_{12}\mp_{34}\right\rangle \right\} $,
we have
\begin{equation}
\left|\pm_{12}\mp_{34}\right\rangle =\frac{1}{\sqrt{2}}\left(\left|1_{13},1_{24}\right\rangle \pm\left|\psi_{13},\psi_{24}\right\rangle \right),\label{c}
\end{equation}
where
\begin{equation}
\begin{array}{ccc}
\left|1_{13}1_{24}\right\rangle  & = & \frac{1}{\sqrt{2}}\left(e_{1}e_{2}e_{3}e_{4}-m_{1}m_{2}m_{3}m_{4}\right),\\
\left|\psi_{13},\psi_{24}\right\rangle  & = & \frac{1}{\sqrt{2}}\left(m_{1}m_{2}e_{3}e_{4}-e_{1}e_{2}m_{3}m_{4}\right).
\end{array}\label{d}
\end{equation}
The initial state of the system is also
\begin{equation}
\begin{array}{ccc}
\left|\Psi_{i}\right\rangle  & = & \left|1_{13},1_{24}\right\rangle \left(\alpha\left|+\right\rangle +\beta\left|-\right\rangle \right)\\
 & = & \frac{1}{\sqrt{2}}\left(e_{1}e_{2}e_{3}e_{4}-m_{1}m_{2}m_{3}m_{4}\right)\left(\alpha\left|+\right\rangle +\beta\left|-\right\rangle \right)\\
 & = & e_{3}e_{4}e_{5}e_{6}\cdot e_{1}e_{2}\left(\frac{\alpha}{2}+\frac{\beta}{2}\right)\\
 &  & +m_{3}m_{4}m_{5}m_{6}\cdot m_{1}m_{2}\left(-\frac{\alpha}{2}+\frac{\beta}{2}\right)\\
 &  & +m_{3}m_{4}e_{5}e_{6}\cdot m_{1}m_{2}\left(-\frac{\alpha}{2}-\frac{\beta}{2}\right)\\
 &  & +e_{3}e_{4}m_{5}m_{6}\cdot e_{1}e_{2}\left(\frac{\alpha}{2}-\frac{\beta}{2}\right).
\end{array}
\end{equation}
It is worth noting that the states $\left|1_{13}1_{24}\right\rangle $ and
$\left|\psi_{13},\psi_{24}\right\rangle $ in the symmetric subspace
and the antisymmetric subspace are different. Thus we repeat the procedure
for the symmetric subspace. First, measure the particles in punctures
3 and 5. If they are the same, simultaneously annihilate the particles
in punctures 3 and 5 as well as those in punctures 4 and 6. The final
state turns to
\begin{equation}
\left|\Psi_{f}\right\rangle =\frac{1}{\sqrt{2}}\left(\alpha\left|+\right\rangle _{12}+\beta\left|-\right\rangle _{12}\right).
\end{equation}
If they are different, use one $\psi$ in each of punctures
1, 2, 3, and 4 to convert the particles, then annihilate the particles
in punctures 3 and 5 and those in punctures 4 and 6, respectively.
\begin{equation}
\left|\Psi_{f}\right\rangle =\frac{-1}{\sqrt{2}}\left(\alpha\left|+\right\rangle _{12}+\beta\left|-\right\rangle _{12}\right).
\end{equation}
 At this point, the final state differs by an overall phase, but this
does not affect the outcome.

\section{The braiding scheme for the measurement-based mixed-boundary punctures}

Based on the above teleportation scheme, we present in this section
the most representative braiding scheme for measurement-based mixed-boundary
punctures of Ising anyons. To this end, we need at least four Ising
anyons (eight mixed-boundary punctures, as shown in Fig.6), two of
which serve as auxiliary qubits created from the vacuum, while the
other two are the main subjects of the braiding. After the braiding
process is completed, the two auxiliary qubits fuse back into the
vacuum, thereby completing the entire scheme (Fig.7).

\selectlanguage{english}
\begin{figure}
\begin{center}
\includegraphics[clip,scale=0.4]{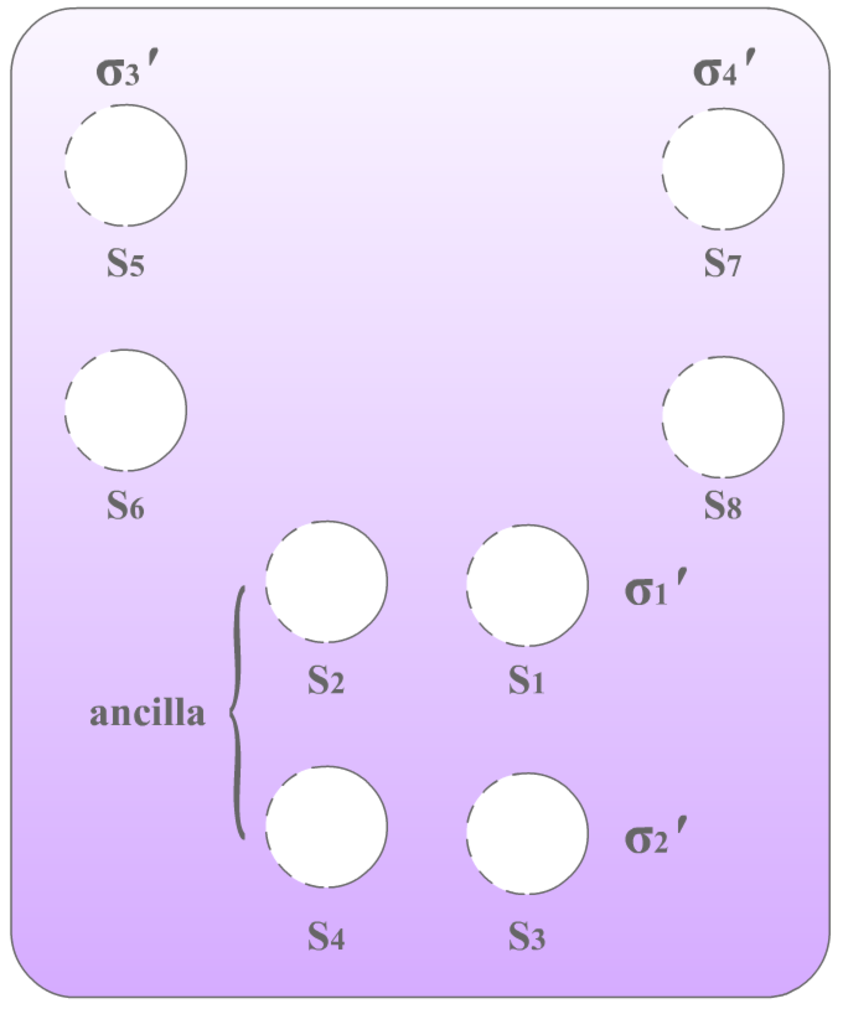}\caption{The quantum masking scheme for the measurement-based mixed-boundary
punctures.}
\end{center}
\end{figure}

\begin{figure}
\begin{center}
\includegraphics[clip,scale=0.55]{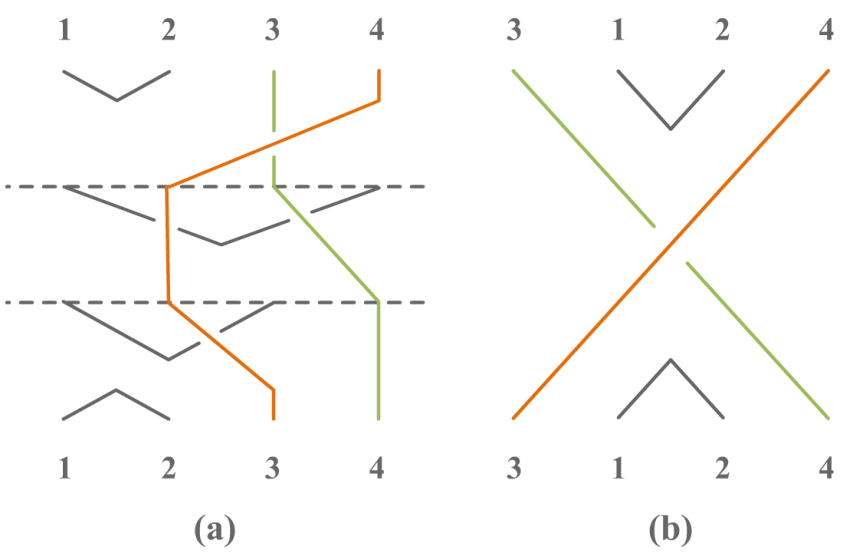}\caption{The braiding scheme for the measurement-based mixed-boundary punctures.(a) Detailed process schematic of the braiding scheme.(b) Simplified
effect schematic of the braiding scheme.}
\end{center}
\end{figure}

In this braiding scheme, $\sigma_{1}^{'},\sigma_{2}^{'}$ are two ancilla
qubits, where punctures $s_{1},s_{2}$ belong to $\sigma_{1}^{'}$ (denoted
by $1^{'}$) and $s_{3},s_{4}$ belong to $\sigma_{2}^{'}$ (denoted
by $2^{'}$). $\sigma_{3}^{'},\sigma_{4}^{'}$ are the two qubits
to be braided, while $\sigma_{1}^{'},\sigma_{2}^{'}$ serve as ancillas,
created from the vacuum and eventually annihilated back into the vacuum.
\begin{itemize}
\item The symmetric subspace
\end{itemize}
The eigenvector form in the symmetric subspace is given in Eq.(\ref{a})
and Eq.(\ref{b}). The initial state of the system is
\begin{equation}
\left|\Psi_{i}\right\rangle =\left|1_{13},1_{24}\right\rangle \left(\alpha\left|++\right\rangle _{5678}+\beta\left|--\right\rangle _{5678}\right),
\end{equation}
then we change the representation into Ising anyons. It is noteworthy
that the unitary transformation $M$ from $\left\{ \left(1^{'}2^{'}\right);\left(3^{'}4^{'}\right)\right\} $
to $\left\{ \left(1^{'}3^{'}\right);\left(2^{'}4^{'}\right)\right\} $
can be written as
\begin{equation}
M^{e}\left(\begin{array}{c}
\left|1_{1^{'}2^{'}}1_{3^{'}4^{'}}\right\rangle \\
\left|\psi_{1^{'}2^{'}}\psi_{3^{'}4^{'}}\right\rangle
\end{array}\right)=\left(\begin{array}{c}
\left|1_{1^{'}3^{'}}1_{2^{'}4^{'}}\right\rangle \\
\left|\psi_{1^{'}3^{'}}\psi_{2^{'}4^{'}}\right\rangle
\end{array}\right),\label{e0}
\end{equation}
thus we have
\begin{equation}
M^{e}=\frac{{\rm e}^{{\rm i}\frac{\pi}{8}}}{\sqrt{2}}\left(\begin{array}{cc}
1 & -{\rm i}\\
-{\rm i} & 1
\end{array}\right).\label{e}
\end{equation}
Similarly,
\begin{equation}
M^{o}\left(\begin{array}{c}
\left|1_{1^{'}2^{'}}\psi_{3^{'}4^{'}}\right\rangle \\
\left|\psi_{1^{'}2^{'}}1_{3^{'}4^{'}}\right\rangle
\end{array}\right)=\left(\begin{array}{c}
\left|1_{1^{'}3^{'}}\psi_{2^{'}4^{'}}\right\rangle \\
\left|\psi_{1^{'}3^{'}}1_{2^{'}4^{'}}\right\rangle
\end{array}\right),\label{f0}
\end{equation}
thus we have
\begin{equation}
M^{o}=\frac{{\rm e}^{{\rm i}\frac{\pi}{8}}}{\sqrt{2}}\left(\begin{array}{cc}
1 & -{\rm i}\\
-{\rm i} & 1
\end{array}\right).\label{f}
\end{equation}
It should be noted that when the subscript number is unprimed, it
indicates the puncture index; when it is primed, it indicates the
Ising anyon index. For example, $\left|1_{13},1_{24}\right\rangle =\left|1_{1^{'}2^{'}}\right\rangle $.
The initial state in the Ising anyons representation reads
{\small\setlength{\arraycolsep}{1.5pt}
\begin{equation}
\begin{array}{ccc}
\left|\Psi_{i}\right\rangle  & = & \left|1_{1^{'}2^{'}}\right\rangle \left[\alpha\left(\left|1_{3^{'}4^{'}}\right\rangle +\left|\psi_{3^{'}4^{'}}\right\rangle \right)+\beta\left(\left|1_{3^{'}4^{'}}\right\rangle -\left|\psi_{3^{'}4^{'}}\right\rangle \right)\right]\\
 & = & \left(\alpha+\beta\right)\left|1_{1^{'}2^{'}}1_{3^{'}4^{'}}\right\rangle +\left(\alpha-\beta\right)\left|1_{1^{'}2^{'}}\psi_{3^{'}4^{'}}\right\rangle \\
 & = & \frac{{\rm e}^{-{\rm i}\frac{\pi}{8}}}{\sqrt{2}}\left[\left(\alpha+\beta\right)\left(\left|1_{1^{'}3^{'}}1_{2^{'}4^{'}}\right\rangle +{\rm i}\left|\psi_{1^{'}3^{'}}\psi_{2^{'}4^{'}}\right\rangle \right)\right.\\
 &  & +\left(\alpha-\beta\right)\left(\left|1_{1^{'}3^{'}}\psi_{2^{'}4^{'}}\right\rangle +{\rm i}\left|\psi_{1^{'}3^{'}}1_{2^{'}4^{'}}\right\rangle \right).
\end{array}
\end{equation}}
Then we measure the particle number $n_{1^{'}3^{'}}$ of $\sigma_{1}^{'},\sigma_{3}^{'}$
first,

{\small\setlength{\arraycolsep}{1.5pt}\begin{equation}
\left|\Psi_{a}\right\rangle =\left\{ \begin{array}{c}
\frac{{\rm e}^{-{\rm i}\frac{\pi}{8}}}{\sqrt{2}}\left|1_{1^{'}3^{'}}\right\rangle \left[\left(\alpha+\beta\right)\left|1_{2^{'}4^{'}}\right\rangle +\left(\alpha-\beta\right)\left|\psi_{2^{'}4^{'}}\right\rangle \right],\\
n_{1^{'}3^{'}}=0\\
\frac{{\rm i}{\rm e}^{-{\rm i}\frac{\pi}{8}}}{\sqrt{2}}\left|\psi_{1^{'}3^{'}}\right\rangle \left[\left(\alpha+\beta\right)\left|\psi_{2^{'}4^{'}}\right\rangle +\left(\alpha-\beta\right)\left|1_{2^{'}4^{'}}\right\rangle \right].\\
n_{1^{'}3^{'}}=1
\end{array}\right.\label{g}
\end{equation}}

In the basis $\left\{ \left(1^{'}4^{'}\right);\left(2^{'}3^{'}\right)\right\} $,
the transformation matrix $S$ gives
\begin{equation}
\begin{array}{cc}
\left(\begin{array}{c}
\left|1_{1^{'}3^{'}}1_{2^{'}4^{'}}\right\rangle \\
\left|\psi_{1^{'}3^{'}}\psi_{2^{'}4^{'}}\right\rangle
\end{array}\right) & =S^{e}\left(\begin{array}{c}
\left|1_{1^{'}4^{'}}1_{2^{'}3^{'}}\right\rangle \\
\left|\psi_{1^{'}4^{'}}\psi_{2^{'}3^{'}}\right\rangle
\end{array}\right),\\
\left(\begin{array}{c}
\left|1_{1^{'}3^{'}}\psi_{2^{'}4^{'}}\right\rangle \\
\left|\psi_{1^{'}3^{'}}1_{2^{'}4^{'}}\right\rangle
\end{array}\right) & =S^{o}\left(\begin{array}{c}
\left|1_{1^{'}4^{'}}\psi_{2^{'}3^{'}}\right\rangle \\
\left|\psi_{1^{'}4^{'}}1_{2^{'}3^{'}}\right\rangle
\end{array}\right),
\end{array}
\end{equation}
and
\begin{equation}
S^{e}=\frac{{\rm e}^{-{\rm i}\frac{\pi}{8}}}{\sqrt{2}}\left(\begin{array}{cc}
1 & -1\\
1 & 1
\end{array}\right),\;S^{o}=\frac{{\rm e}^{-{\rm i}\frac{\pi}{8}}}{\sqrt{2}}\left(\begin{array}{cc}
1 & 1\\
-1 & 1
\end{array}\right).
\end{equation}
The second step is the measurement of the particle number $n_{1^{'}4^{'}}$
of $\sigma_{1}^{'},\sigma_{4}^{'}$. After the operation, the state
becomes

{\small\setlength{\arraycolsep}{1.5pt}\begin{equation}
\left|\Psi_{b}\right\rangle =\left\{ \begin{array}{c}
\frac{{\rm e}^{-{\rm i}\frac{\pi}{4}}}{2}\left|1_{1^{'}4^{'}}\right\rangle \left[\left(\alpha+\beta\right)\left|1_{2^{'}3^{'}}\right\rangle +\left(\alpha-\beta\right)\left|\psi_{2^{'}3^{'}}\right\rangle \right],\\
n_{1^{'}3^{'}}=0,n_{1^{'}4^{'}}=0\\
\frac{{\rm e}^{-{\rm i}\frac{\pi}{4}}}{2}\left|\psi_{1^{'}4^{'}}\right\rangle \left[\left(\alpha-\beta\right)\left|1_{2^{'}3^{'}}\right\rangle -\left(\alpha+\beta\right)\left|\psi_{2^{'}3^{'}}\right\rangle \right],\\
n_{1^{'}3^{'}}=0,n_{1^{'}4^{'}}=1\\
\frac{{\rm i}{\rm e}^{-{\rm i}\frac{\pi}{4}}}{2}\left|1_{1^{'}4^{'}}\right\rangle \left[\left(\alpha+\beta\right)\left|1_{2^{'}3^{'}}\right\rangle -\left(\alpha-\beta\right)\left|\psi_{2^{'}3^{'}}\right\rangle \right],\\
n_{1^{'}3^{'}}=1,n_{1^{'}4^{'}}=0\\
\frac{{\rm i}{\rm e}^{-{\rm i}\frac{\pi}{4}}}{2}\left|\psi_{1^{'}4^{'}}\right\rangle \left[\left(\alpha-\beta\right)\left|1_{2^{'}3^{'}}\right\rangle +\left(\alpha+\beta\right)\left|\psi_{2^{'}3^{'}}\right\rangle \right].\\
n_{1^{'}3^{'}}=1,n_{1^{'}4^{'}}=1
\end{array}\right.
\end{equation}}

In the third step, we change the representation into $\left\{ \left(1^{'}2^{'}\right);\left(3^{'}4^{'}\right)\right\} $ under
the transformation $W$
\begin{equation}
\begin{array}{cc}
\left(\begin{array}{c}
\left|1_{1^{'}4^{'}}1_{2^{'}3^{'}}\right\rangle \\
\left|\psi_{1^{'}4^{'}}\psi_{2^{'}3^{'}}\right\rangle
\end{array}\right) & =W^{e}\left(\begin{array}{c}
\left|1_{1^{'}2^{'}}1_{3^{'}4^{'}}\right\rangle \\
\left|\psi_{1^{'}2^{'}}\psi_{3^{'}4^{'}}\right\rangle
\end{array}\right),\\
\left(\begin{array}{c}
\left|1_{1^{'}4^{'}}\psi_{2^{'}3^{'}}\right\rangle \\
\left|\psi_{1^{'}4^{'}}1_{2^{'}3^{'}}\right\rangle
\end{array}\right) & =W^{o}\left(\begin{array}{c}
\left|1_{1^{'}2^{'}}\psi_{3^{'}4^{'}}\right\rangle \\
\left|\psi_{1^{'}2^{'}}1_{3^{'}4^{'}}\right\rangle
\end{array}\right),
\end{array}
\end{equation}
and
\begin{equation}
W^{e}=\frac{1}{\sqrt{2}}\left(\begin{array}{cc}
1 & 1\\
-{\rm i} & {\rm i}
\end{array}\right),\;W^{o}=\frac{1}{\sqrt{2}}\left(\begin{array}{cc}
{\rm i} & -{\rm i}\\
1 & 1
\end{array}\right).
\end{equation}
After the third measurement of the particle number $n_{1^{'}2^{'}}$,
the final state of the system is divided into eight cases, corresponding
to eight different measured values of the particle number $n_{1^{'}3^{'}}$,
$n_{1^{'}4^{'}}$, $n_{1^{'}2^{'}}$. These eight cases can be summarized
into the following four categories, and we also show how the other
three categories can be transformed into the first one.

I. $n_{1^{'}3^{'}}=n_{1^{'}4^{'}}$, $n_{1^{'}2^{'}}=0$
{\small
\begin{equation}
\left|\Psi_{f}\right\rangle _{I}=\frac{{\rm e}^{-{\rm i}\frac{\pi}{4}}}{2\sqrt{2}}\left|1_{1^{'}2^{'}}\right\rangle \left[\left(\alpha+\beta\right)\left|1_{3^{'}4^{'}}\right\rangle +{\rm i}\left(\alpha-\beta\right)\left|\psi_{3^{'}4^{'}}\right\rangle \right].
\end{equation}}

II. $n_{1^{'}3^{'}}\neq n_{1^{'}4^{'}}$, $n_{1^{'}2^{'}}=0$
{\small
\begin{equation}
\left|\Psi_{f}\right\rangle _{II}=\frac{{\rm e}^{-{\rm i}\frac{\pi}{4}}}{2\sqrt{2}}\left|1_{1^{'}2^{'}}\right\rangle \left[\left(\alpha-\beta\right)\left|\psi_{3^{'}4^{'}}\right\rangle +{\rm i}\left(\alpha+\beta\right)\left|1_{3^{'}4^{'}}\right\rangle \right].
\end{equation}}

III. $n_{1^{'}3^{'}}=n_{1^{'}4^{'}}$, $n_{1^{'}2^{'}}=1$
{\footnotesize
\begin{equation}
\left|\Psi_{f}\right\rangle _{III}=\pm\frac{{\rm i}{\rm e}^{-{\rm i}\frac{\pi}{4}}}{2\sqrt{2}}\left|\psi_{1^{'}2^{'}}\right\rangle \left[\left(\alpha+\beta\right)\left|\psi_{3^{'}4^{'}}\right\rangle -{\rm i}\left(\alpha-\beta\right)\left|1_{3^{'}4^{'}}\right\rangle \right].
\end{equation}}

IV. $n_{1^{'}3^{'}}\neq n_{1^{'}4^{'}}$, $n_{1^{'}2^{'}}=1$
{\footnotesize
\begin{equation}
\left|\Psi_{f}\right\rangle _{IV}=\pm\frac{{\rm i}{\rm e}^{-{\rm i}\frac{\pi}{4}}}{2\sqrt{2}}\left|\psi_{1^{'}2^{'}}\right\rangle \left[\left(\alpha-\beta\right)\left|1_{3^{'}4^{'}}\right\rangle -{\rm i}\left(\alpha+\beta\right)\left|\psi_{3^{'}4^{'}}\right\rangle \right].\label{h}
\end{equation}}
The form of $\left|\Psi_{f}\right\rangle _{I}$ indicates that the
Ising anyons $\sigma_{3}^{'},\sigma_{4}^{'}$ in the entire system
have undergone braiding. Here we define a braiding matrix $R$,
\begin{equation}
R=\left(\begin{array}{cc}
1 & 0\\
0 & {\rm i}
\end{array}\right)=ZR^{-1},
\end{equation}
where $Z$ is the Pauli operator, and $Z=R^{2}$. Under this operation,
we can conclude
\begin{equation}
\begin{array}{ccc}
\left|\Psi_{f}\right\rangle _{I} & = & R\left|\Psi_{i}\right\rangle ,\\
\left|\Psi_{f}\right\rangle _{II} & = & iR^{*}\left|\Psi_{i}\right\rangle ,\\
\left|\Psi_{f}\right\rangle _{III} & = & R^{-1}\left|\Psi_{i}\right\rangle ,\\
\left|\Psi_{f}\right\rangle _{IV} & = & -iR\left|\Psi_{i}\right\rangle .
\end{array}
\end{equation}

Compared with previous schemes that involve moving punctures, from
an operational perspective, for Ising anyons $\sigma_{3}^{'},\sigma_{4}^{'}$,
braiding puncture 5 around puncture 7 once realizes the transition
between the states $\left|++\right\rangle $ and $\left|--\right\rangle $.
That is, the vacuum state $\left|1_{3^{'}4^{'}}\right\rangle $ remains
unchanged while the $\left|\psi_{3^{'}4^{'}}\right\rangle $ flips.
Specifically, through the operation $-iZ$, $\left|\Psi_{f}\right\rangle _{II}$
can be transformed into $\left|\Psi_{f}\right\rangle _{I}$ ($\left|\Psi_{f}\right\rangle _{I}=-iZ\left|\Psi_{f}\right\rangle _{II}$).
For $\left|\Psi_{f}\right\rangle _{III}$, first braid puncture 5
around puncture 7 once, then create a pair of $\psi$ particles in
punctures 3 and 4, and another pair $\psi$ in punctures 7 and 8.
This respectively implements the exchange between $\left|1_{1^{'}2^{'}}\right\rangle $
and $\left|\psi_{1^{'}2^{'}}\right\rangle $ for anyons $\sigma_{1}^{'},\sigma_{2}^{'}$,
and the exchange between $\left|1_{3^{'}4^{'}}\right\rangle $ and
$\left|\psi_{3^{'}4^{'}}\right\rangle $ for anyons $\sigma_{3}^{'},\sigma_{4}^{'}$.
Then $\left|\Psi_{f}\right\rangle _{III}$ can be transformed into
$\left|\Psi_{f}\right\rangle _{I}$. For $\left|\Psi_{f}\right\rangle _{IV}$,
simply creating a pair of $\psi$ particles in punctures 3 and 4 and
another pair in punctures 7 and 8 suffices to turn $\left|\Psi_{f}\right\rangle _{IV}$
into $\left|\Psi_{f}\right\rangle _{I}$.
\begin{itemize}
\item The antisymmetric subspace
\end{itemize}
The eigenvectors of the antisymmetric subspace are shown in Eq.(\ref{c})
and Eq.(\ref{d}) above, and the initial state is given by the following
equation.
{\small\setlength{\arraycolsep}{1.5pt}\begin{equation}
\begin{array}{ccc}
\left|\Psi_{i}\right\rangle  & = & \left|1_{13},1_{24}\right\rangle \left(\alpha\left|++\right\rangle _{5678}+\beta\left|--\right\rangle _{5678}\right)\\
 & = & \left|1_{1^{'}2^{'}}\right\rangle \left[\alpha\left(\left|1_{3^{'}4^{'}}\right\rangle +\left|\psi_{3^{'}4^{'}}\right\rangle \right)+\beta\left(\left|1_{3^{'}4^{'}}\right\rangle -\left|\psi_{3^{'}4^{'}}\right\rangle \right)\right].
\end{array}\label{anti-init}
\end{equation}}
It should be particularly noted that, although the forms of Eq.(\ref{a})
and Eq.(\ref{c}) in the antisymmetric subspace are the same, the
expressions in Eq.(\ref{b}) and Eq.(\ref{d}) are entirely different
between the symmetric subspace and the antisymmetric subspace. According
to the transformation matrices Eq.(\ref{e0}), Eq.(\ref{e}), Eq.(\ref{f0})
and Eq.(\ref{f}), we have
\begin{equation}
\begin{array}{cc}
\left|\Psi_{i}\right\rangle = & \frac{{\rm e}^{-{\rm i}\frac{\pi}{8}}}{\sqrt{2}}\left[\left(\alpha+\beta\right)\left(\left|1_{1^{'}3^{'}}1_{2^{'}4^{'}}\right\rangle +{\rm i}\left|\psi_{1^{'}3^{'}}\psi_{2^{'}4^{'}}\right\rangle \right)\right.\\
 & +\left(\alpha-\beta\right)\left(\left|1_{1^{'}3^{'}}\psi_{2^{'}4^{'}}\right\rangle +{\rm i}\left|\psi_{1^{'}3^{'}}1_{2^{'}4^{'}}\right\rangle \right).
\end{array}\label{anti-trans}
\end{equation}
We repeat the corresponding steps for the symmetric subspace, i.e.,
Eq.(\ref{g}) --Eq.(\ref{h}), and obtain final-state results for
the antisymmetric subspace that are exactly the same as those for
the symmetric subspace.

Similarly, in comparison with the scheme involving moving punctures,
the basic operations in the antisymmetric subspace are the same as
those in the symmetric subspace. The only difference is that the interchange
between the vacuum state $\left|1\right\rangle $ and $\left|\psi\right\rangle $
for anyons $\sigma_{1}^{'},\sigma_{2}^{'}$ is achieved by applying
two $\psi$ particles to puncture $1$ and $2$, while the interchange
between the vacuum state $\left|1\right\rangle $ and $\left|\psi\right\rangle $
for anyons $\sigma_{3}^{'},\sigma_{4}^{'}$ is achieved by applying
two $\psi$ particles to puncture $5$ and $6$.

Finally, with the help of auxiliary qubits $1,2$, we realized the
braiding operation of anyons $\sigma_{3}^{'},\sigma_{4}^{'}$ using
only measurements (as shown in Fig.7). The auxiliary qubits $1,2$
were initially created by splitting from the vacuum and eventually
fused back into the vacuum, resulting in a final state of the system
that corresponds to the state after braiding of qubits $3$ and $4$.

\section{The quantum masking scheme for the measurement-based mixed-boundary
punctures}

In this section, we discuss a preliminary measurement-based quantum
masking scheme in both the symmetric and antisymmetric subspaces under
the fusion basis $\left\{ \left|1\right\rangle ,\left|\psi\right\rangle \right\} $,
respectively. In Mao-Sheng Li et al.'s research \cite{li}, they proposed
a mapping scheme that enables information to be transferred through
correlations among quantum states rather than through the states themselves.
Here, we take the simplest two-dimensional case as an example to demonstrate,
in the fusion basis, what correspondence between the vacuum state
and the Ising anyon states can similarly exhibit this masking effect.

In reference \cite{li}, the information could be transported in the
correlation under the mapping
\begin{equation}
\begin{array}{ccc}
\left|0\right\rangle  & \rightarrow & \frac{\left|00\right\rangle +\left|11\right\rangle }{\sqrt{2}}\otimes\frac{\left|00\right\rangle +\left|11\right\rangle }{\sqrt{2}},\\
\left|1\right\rangle  & \rightarrow & \frac{\left|00\right\rangle -\left|11\right\rangle }{\sqrt{2}}\otimes\frac{\left|00\right\rangle -\left|11\right\rangle }{\sqrt{2}}.
\end{array}
\end{equation}
Under this mapping from 1 qubit to 4 qubits, the reduced density matrices
of all subsystems are identical, and the information is masked in
the correlations. In the symmetric subspace, according to Eq.(\ref{a})
and Eq.(\ref{b}), the mapping is natural,
\begin{equation}
\begin{array}{ccc}
\left|1\right\rangle  & \rightarrow & \left|++\right\rangle \otimes\left|++\right\rangle ,\\
\left|\psi\right\rangle  & \rightarrow & \left|--\right\rangle \otimes\left|--\right\rangle .
\end{array}
\end{equation}
In the antisymmetric subspace, we make the following mapping (see
Eq.(\ref{c}) and Eq.(\ref{d}))
\begin{equation}
\begin{array}{ccc}
\left|1\right\rangle  & \rightarrow & \left|+-\right\rangle \otimes\left|+-\right\rangle ,\\
\left|\psi\right\rangle  & \rightarrow & \left|-+\right\rangle \otimes\left|-+\right\rangle .
\end{array}
\end{equation}
Through these two subspace mappings, the information is masked in
the correlations among the subsystems. We give a proof in the symmetric
subspace as an example.

$Proof.$ Assume an arbitrary state in the fusion basis $\left|\phi\right\rangle =\alpha\left|1\right\rangle +\beta\left|\psi\right\rangle $
and $\left|\alpha\right|^{2}+\left|\beta\right|^{2}=1$. Next, we
map the state into
\begin{equation}
\left|\varPhi\right\rangle =\alpha\left|++\right\rangle \otimes\left|++\right\rangle +\beta\left|--\right\rangle \otimes\left|--\right\rangle .
\end{equation}
Now let us examine the reduced density matrices of the subsystems
after the mapping. If the reduced density matrices of all subsystems
are equal, this indicates that the information is masked in the correlations
among the subsystems. In the fusion basis $\left\{ \left|1\right\rangle ,\left|\psi\right\rangle \right\} $
\begin{equation}
\begin{array}{ccc}
\left|\varPhi\right\rangle  & = & \frac{1}{2}\left(\alpha+\beta\right)\left(\left|1111\right\rangle +\left|\psi\psi\psi\psi\right\rangle \right)\\
 & + & \frac{1}{2}\left(\alpha-\beta\right)\left(\left|11\psi\psi\right\rangle +\left|\psi\psi11\right\rangle \right).
\end{array}
\end{equation}
For the first subspace, the reduced density matrix is $\rho_{1}=tr_{234}\left(\left|\varPhi\right\rangle \left\langle \varPhi\right|\right)$.
Because of the orthogonality of $\left|111\right\rangle $, $\left|\psi\psi\psi\right\rangle $,
$\left|1\psi\psi\right\rangle $, $\left|\psi11\right\rangle $, we
have
\[
\begin{array}{ccc}
\rho_{1} & = & \frac{1}{4}\left(\left|\alpha+\beta\right|^{2}+\left|\alpha-\beta\right|^{2}\right)\left(\left|1\right\rangle \left\langle 1\right|+\left|\psi\right\rangle \left\langle \psi\right|\right)\\
 & = & \frac{1}{2}\left(\left|1\right\rangle \left\langle 1\right|+\left|\psi\right\rangle \left\langle \psi\right|\right)=\frac{I}{2}.
\end{array}
\]
Likewise, we can also get $\rho_{1}=\rho_{2}=\rho_{3}=\rho_{4}=\frac{I}{2}$.

$End\:Proof$

\section{Conclusion and discussion}

The toric code (or surface code) proposed by Kitaev, which hosts Abelian
anyons, is renowned for its exact solvability and ease of manipulation.
However, for topological quantum computation, only non-Abelian anyons
are meaningful. For this reason, researchers have found that by introducing
``defects'' into the toric code lattice model, one can simulate non-Abelian
anyons, thereby enabling topological quantum computation---such as
error-correcting coding---on this readily controllable model. Such
defects can be realized by puncturing or twisting the toric code lattice.
Benhemou et al. proposed a mixed-boundary puncture model that combines
the advantages of both types of defects on the toric code. Subsequently,
building upon this model, we have constructed single-qubit quantum
gates and a universal Clifford gate set---including CNOT, Hadamard,
and Phase gates---and have also provided the braid group representation
under this model, thereby conducting a preliminary exploration of
the feasibility of fault-tolerant quantum computation.

However, for the mixed-boundary puncture model, the implementation
of quantum gates and circuits relies on moving the mixed-boundary
punctures through various operations on the toric code. So, is there
a way to achieve this without moving them? Inspired by the measurement-based
scheme proposed by H. X. Zheng et al., we put forward a measurement-based
protocol for the mixed-boundary puncture model, which enables the
teleportation and braiding protocols without physically moving the
mixed-boundary punctures, and also demonstrates a preliminary quantum
masking scheme in the measurement-based fusion basis.

Performing teleportation, braiding, and quantum masking solely through
measurements, without physically moving the punctures, can significantly
reduce the complexity of physical operations and simplify experimental
implementation. Moving punctures requires precise control over boundary
conditions and timing on the lattice, which can easily introduce local
errors and decoherence. Measurement, by contrast, is a more mature
and readily executable operation. Repeatedly moving punctures can
accumulate gate-operation errors, whereas a measurement-only approach
can improve fidelity while simultaneously enhancing fault tolerance
and lowering hardware requirements. In the fusion basis, measurements
can directly extract correlation information, making it easier to
implement schemes that mask information in subsystem correlations
without destroying topological protection. Moreover, measurement-based
protocols can be scaled to multi-qubit systems via pre-designed measurement
patterns and feedback loops, facilitating the implementation of logical
gates in distributed quantum computing or quantum networks, and are
therefore more suitable for large-scale fault-tolerant quantum computation
than point-by-point puncture movement.

\section{Acknowledgement}

The research was supported by the Fundamental Research Funds for the
Central Universities, China No.2022JKF02024 and Project 2026JSZ24.


\end{document}